\documentclass[journal]{IEEEtran}
\IEEEoverridecommandlockouts 
 
\usepackage{xcolor}
\usepackage{cite} 
\usepackage{amsmath,amssymb,amsfonts}
\usepackage{extarrows}
\usepackage{algorithmic}
\usepackage{multirow}
\usepackage{graphicx}
\usepackage{textcomp}
\usepackage{cuted} 
\usepackage{subfigure}
\usepackage{tcolorbox}
\usepackage{balance} 
\usepackage{arydshln}
\usepackage{bm}
\usepackage{todonotes}
\usepackage{algorithm}
\usepackage{algorithmic}
\usepackage{etoolbox}
\def\BibTeX{{\rm B\kern-.05em{\sc i\kern-.025em b}\kern-.08em
    T\kern-.1667em\lower.7ex\hbox{E}\kern-.125emX}}
\newtheorem{remark}{Remark}
\newtheorem{assumption}{Assumption}

\newtheorem{corollary}{Corollary}
\newtheorem{theorem}{Theorem}
\newtheorem{proposition}{Proposition}
\newtheorem{definition}{Definition}
\def\BibTeX{{\rm B\kern-.05em{\sc i\kern-.025em b}\kern-.08em
		T\kern-.1667em\lower.7ex\hbox{E}\kern-.125emX}}
\begin{document}
 \linespread{1}	
\title{An  ISS-Based Stability Analysis Framework for Neural Lyapunov Control for Nonlinear Systems}

\author{{Hefu~Ye,~\IEEEmembership{Member,~IEEE},
Hongjian~Chen, Yan~Tan,\\
Shiyong~Zhu, Jiangshuai~Huang,~\IEEEmembership{Member,~IEEE},
and~Yongduan~Song$^*$,~\IEEEmembership{Fellow,~IEEE}}%
\thanks{{Hefu Ye is with the Department of Mechanical and
Automation Engineering, The Chinese University of Hong Kong, Hong Kong,
China (e-mail: hefuye@cuhk.edu.hk).}}%
\thanks{{Hongjian Chen is with the School of Electrical and
Electronic Engineering, Nanyang Technological University, Singapore
(e-mail: hongjian001@e.ntu.edu.sg).}}%
\thanks{{Yan Tan  {and} Jiangshuai Huang are
with the School of Automation, Chongqing University, Chongqing, China
(e-mail: tanyan@stu.cqu.edu.cn, jshuang@cqu.edu.cn).}}%
\thanks{{Shiyong Zhu is with the School of Data Science,
Lingnan University, Hong Kong, China (e-mail: zhusy0904@gmail.com).}}%
\thanks{{Yongduan Song is with the School of Data Science,
Lingnan University, Hong Kong, China, and also with the School of
Automation, Chongqing University, Chongqing, China
(e-mail: ydsong@cqu.edu.cn).}}}

\maketitle
\pagestyle{plain}
\thispagestyle{plain}

\begin{abstract}
Stability guarantees for learned feedback must extend beyond the states observed during training. In this paper, we develop an input-to-state stability (ISS) framework that quantifies the effect of finite sample coverage for nonlinear plants with unknown dynamics. Specifically, starting from local linear feedback, we learn a neural correction and a Lyapunov function that is positive definite by construction. Each candidate is evaluated using state derivatives measured under its feedback law. The difference between the Lyapunov decrease residual at a state and that at its nearest sample enters the analysis as a scalar disturbance. A Lipschitz bound on this discrepancy and the maximum sampled violation yield a sufficient condition for forward invariance and an explicit ultimate state bound without a separate formal counterexample search. When the origin is an equilibrium and the prescribed decrease holds throughout an admissible sublevel, trajectories starting there converge exponentially, making the sublevel an inner estimate of the practical region of attraction (RoA). Simulations illustrate nominal stabilization and grid screening of candidate RoA.
\end{abstract}

\section{Introduction}
 
Feedback control is central to the operation of nonlinear systems in applications ranging from robotics to industrial processes, where state and actuator limits constrain the operating region. Model-based synthesis relies on a description of the plant dynamics over that region.  {When an accurate model is difficult to obtain, measured trajectories provide information about the plant's nonlinear behavior~\cite{Boffi2020}. Neural Lyapunov control jointly learns a feedback law and a neural Lyapunov function, with the latter serving as a candidate certificate of closed-loop stability. The ability to use trajectory measurements in this joint design has attracted growing interest in nonlinear control.} For equilibrium stabilization, a standard Lyapunov argument seeks a positive-definite function that decreases along the closed-loop dynamics throughout a neighborhood of the equilibrium~\cite{khalil2002nonlinear}. The certification problem is to assess this decrease condition across a continuous region from finitely many closed-loop measurements.

A widely used approach in neural Lyapunov control alternates training with formal verification. At each verification step, a representation of the closed-loop dynamics is used to search for violations of the Lyapunov conditions over a continuous state domain~\cite{Chang2019,Zhou2022}. In the $\delta$-complete approach of~\cite{Chang2019}, an unsatisfiability result rules out violations of the encoded condition throughout the verification domain. A $\delta$-satisfiable result pertains to a relaxation of that condition at the prescribed tolerance. Repeatedly solving these nonlinear feasibility problems can be computationally demanding. Neural certificate methods have also been developed for robust stabilization under unstructured uncertainties~\cite{Wei2024} and output-feedback synthesis~\cite{YangOutputFeedback2024}, alongside physics-informed learning methods~\cite{LiuPINN2025} and neural input-to-state stability (ISS) certificates for interconnected systems~\cite{ZhouString2025}.

The need for stability guarantees has also motivated work on how the plant dynamics are represented and which properties the certificate satisfies by construction. Finite-sample error bounds for bilinear Koopman models support the design of exponentially stabilizing feedback~\cite{Strasser2025Koopman}. Dissipativity-based synthesis uses learned storage and supply-rate functions to derive stabilizing feedback and establish optimality for the resulting cost~\cite{WangDissipativity2026}. The invertible architecture of PolarNet enforces a unique critical point at the origin for the Lyapunov candidate~\cite{ZhongPolarNet2026}. A further advance extends neural Lyapunov control from equilibrium stabilization to robust trajectory tracking through learned nonlinear output regulators for time-varying references~\cite{YeSongHuangOutputRegulation}. {A central challenge in neural Lyapunov control is to use finitely many trajectory measurements to estimate how much the prescribed Lyapunov decrease condition can be violated at unsampled states within the operating region.}

To address this problem, we develop an analysis framework that connects Lyapunov decrease evaluated from closed-loop measurements to stability over the operating region. First, an available local linearization supplies a locally stabilizing baseline feedback law for initial data collection. We then alternate training a structured Lyapunov function with derivative-free updates of a neural correction to the baseline. Each trial controller is applied to the plant, and the state derivatives measured during its own runs are used to evaluate the Lyapunov decrease residual at the sampled states.

The main contribution is an ISS-based analytical framework that characterizes the relationship between finite-sample Lyapunov decrease violations, sample coverage, and practical stability over a continuous state region. 
We treat the difference between the Lyapunov decrease residual at a state and that at its nearest sample as a scalar disturbance. Under suitable regularity conditions, the resulting disturbance can be bounded over the operating region in terms of the available sample coverage. {From a theoretical perspective, we establish sufficient conditions under which a candidate sublevel set is a forward-invariant inner estimate of the practical RoA, provided that a valid bound on the Lyapunov residual variation is available. In practical applications, the proposed method   provides numerical estimates for the candidate  attraction regions, from which the initial state for the learned controller can be selected.} 
This framework removes the repeated nonlinear feasibility queries over the continuous state domain used in the aforementioned works~\cite{Chang2019,Zhou2022,Wei2024,YangOutputFeedback2024,LiuPINN2025,ZhouString2025}. Furthermore, it clarifies how reducing either the sampled decrease violations or the sample coverage error can tighten the resulting stability guarantee.


\section{Preliminaries and Problem Formulation}

\subsection{System and Control Objective}
Consider the control-affine nonlinear system
\begin{equation}\label{system}
 \dot{\bm{x}}=\bm{f}(\bm{x})+\bm{g}(\bm{x})\bm{u},
\end{equation}
where $\bm{x}\in\mathcal X\subset\mathbb R^n$, $\bm{u}\in\mathcal U\subset\mathbb R^m$, and $\mathcal X$ and $\mathcal U$ are compact neighborhoods of the origin. The vector fields $\bm{f}$ and $\bm{g}$ are unknown.
\begin{assumption}\label{ass:plant}
The vector fields $\bm f$ and $\bm g$ are continuously differentiable on a neighborhood of $\mathcal X$, with $\bm f(\bm0)=\bm0$.
The local matrices
\begin{equation}\label{eq:local-matrices}
\begin{aligned}
\bm A=\left.\frac{\partial\bm f(\bm x)}{\partial\bm x}\right|_{\bm x=\bm0},~~
\bm B=\bm g(\bm0)
\end{aligned}
\end{equation}
are available, and the pair $(\bm A,\bm B)$ is controllable.
\end{assumption}

\begin{definition}[{[\citen{khalil2002nonlinear}]}]\label{def:liss}
Consider the system $\dot{\bm{x}}=\bm{F}(\bm{x}, {\bm v})$ where $\bm{F}(\bm{0},\bm{0})=\bm{0}$ and $\bm{F}$ is smooth. The system is locally input-to-state stable (ISS) with respect to $ {\bm v}$ if there exist constants $r_x, {r_v}>0$, a function $\beta\in\mathcal{KL}$, and a function $\gamma\in\mathcal K$ such that, for every initial state with $\|\bm{x}(0)\|\leq r_x$ and every {bounded input} with $\| {\bm v}\|_{[0,\infty) }\leq  {r_v}$, the solution exists for all $t\geq0$ and satisfies
\begin{equation}\label{eq:iss}
 \|\bm{x}(t)\|\leq\beta(\|\bm{x}(0)\|,t)+\gamma(\| {\bm v}\|_{[0,t],\infty}).
\end{equation} 
\end{definition}

\begin{definition}\label{def:practical-iss}
The system in Definition \ref{def:liss} is locally practically ISS if, under the same type of initial-state and  {input restrictions}, its solutions exist for all $t\geq0$, and satisfy
\begin{equation}\label{eq:practical-iss-definition}
 \|\bm{x}(t)\|\leq\beta(\|\bm{x}(0)\|,t)+\gamma(\| {\bm v}\|_{[0,t],\infty})+c,
\end{equation}
for some $\beta\in\mathcal{KL}$, $\gamma\in\mathcal K$, and constant $c\geq0$. The case $c=0$ recovers local ISS.  
\end{definition}
 
 The control objective is to learn a controller $\bm u=\bm u_{\bm\theta_u}(\bm x)$ that renders the origin locally (or practical) asymptotically stable, and to estimate its practical RoA using a learned Lyapunov function. Specifically, we seek a Lyapunov sublevel set $\Omega_\ell\subseteq\mathcal R_A(\varepsilon)$ such that  the closed-loop solution exists for all $\bm x(0)\in\Omega_\ell,t\geq0$, satisfies $\bm x \in\mathcal X$ and $\bm u   \in\mathcal U$, and obeys $	\limsup_{t\to\infty} \|\bm x(t)\|\leq\varepsilon$ with $\varepsilon$ being a small constant. A further objective is to enlarge this admissible estimate through iterative trajectory collection and controller refinement.

\subsection{ISS Lyapunov Condition and Region of Attraction}
\begin{definition}[ISS Lyapunov function]\label{def:iss-lyapunov}
A continuously differentiable positive-definite function $V$ is a local ISS Lyapunov function if, on a neighborhood of the origin,
\begin{equation}\label{eq:issV}
 \begin{aligned}
 \alpha_1(\|\bm{x}\|)\leq V(\bm{x})&\leq\alpha_2(\|\bm{x}\|),\\
 \dot V(\bm{x})&\leq-\alpha_3(\|\bm{x}\|)+\sigma(\| {\bm v}\|),
 \end{aligned}
\end{equation}
for suitable class-$\mathcal K$ functions $\alpha_1$, $\alpha_2$, $\alpha_3$, and $\sigma$.  
\end{definition}

\begin{definition}[Region of Attraction (RoA)]
	Given a feedback $\bm u(\bm x)$ and a tolerance $\varepsilon\geq 0$,
	the   region of attraction is defined as
	\begin{equation}\label{eq:roa-definition}
		\begin{aligned}
			\mathcal R_A(\varepsilon):=\bigl\{\bm x_0\in\mathcal X:\;&
			\limsup_{t\to\infty}\|\bm x(t)\|\leq\varepsilon,\\
			&\bm x(t)\in\mathcal X,\ 
			\bm u(t)\in\mathcal U,\ \forall t\geq0
			\bigr\},
		\end{aligned}
	\end{equation}
	where each corresponding trajectory exists for all $t\geq0$.
	For $\varepsilon=0$, $\mathcal R_A(0)$ reduces to the conventional
	RoA, whereas for $\varepsilon>0$,
	$\mathcal R_A(\varepsilon)$ defines the practical RoA.
\end{definition}

\section{Initial Data and Network Structures}
\subsection{Local Linear Initialization}
Choose $\bm K$ such that $\bm A_c=\bm A+\bm B\bm K$ is Hurwitz and solve
\begin{equation}\label{eq:baseline}
\bm A_c^\top\bm P+\bm P\bm A_c=-\bm I,\qquad\bm P\succ0.
\end{equation}
The linear feedback $\bm u_0=\bm K\bm x$ locally stabilizes the nonlinear plant under Assumption~\ref{ass:plant}. Initial trajectories are collected from nearby admissible initial states under this feedback.

As in \cite{Strasser2025Koopman}, the state and its time derivative are assumed available for data collection. For a given controller $\bm u_{\bm\theta_u}$, closed-loop trajectories from the selected initial states yield the dataset
\begin{equation}\label{eq:onpolicy-data}
\mathcal D=\{(\bm x_i,\dot{\bm x}_i)\}_{i=1}^{N},
\end{equation}
where $i=1,\ldots,N$ indexes the samples, and $N$ is the total number of samples collected across the selected closed-loop trajectories under the current controller. Each pair consists of the state $\bm x_i=\bm x(t_i)$ and its derivative $\dot{\bm x}_i=\dot{\bm x}(t_i)$ recorded at the same sampling instant. Whenever the controller parameters are updated, the system is run under the updated feedback to regenerate $\mathcal D$. The resulting data are then used to evaluate the learning losses in \eqref{eq:losses} and the Lyapunov decrease condition for that controller.

\subsection{Controller and Lyapunov Networks}
For $j\in\{u,V\}$, use the following fully connected network:
\begin{equation}\label{eq:network}
\begin{aligned}
	\bm h_j^{(0)}&=\bm x,\\
\bm h_j^{(l)}&=\tanh(\bm W_j^{(l)}\bm h_j^{(l-1)}+\bm b_j^{(l)}),\\
\bm h_j^{(L_j)}&=\bm W_j^{(L_j)}\bm h_j^{(L_j-1)}+\bm b_j^{(L_j)},
\end{aligned}
\end{equation}
where $l=1,\ldots,L_j-1$ and $L_j\geq2$ is the output-layer index. For layer widths $n_{j,l}$, $\bm W_j^{(l)}\in\mathbb R^{n_{j,l}\times n_{j,l-1}}$ and $\bm b_j^{(l)}\in\mathbb R^{n_{j,l}}$. The parameter vector $\bm\theta_j$ collects the trainable weights and biases.  Note that all biases $\bm b_j$ of the feature network used to construct the Lyapunov function $V_{\bm\theta_V}$ are fixed at zero, while the controller network biases remain trainable.

Define the feedback and Lyapunov candidate by
\begin{equation}\label{eq:policy}
	\begin{aligned}
\bm u_{\bm\theta_u} & =\bm K\bm x+\bm\pi_{\bm\theta_u}(\bm x), ~ \\
V_{\bm\theta_V} & =\bm x^\top\bm P\bm x+\|\bm\varphi_{\bm\theta_V}(\bm x)\|^2,
\end{aligned}
\end{equation}
where $\bm\pi_{\bm\theta_u}=\bm h_u^{(L_u)}$ and $\bm\varphi_{\bm\theta_V}=\bm h_V^{(L_V)}$. The initial compensation is set identically to zero. Since $\tanh(0)=0$, the zero feature biases imply $\bm\varphi_{\bm\theta_V}(\bm0)=\bm0$. Thus $V$ is positive definite independently of training, and
\begin{equation}\label{eq:quadratic}
p_1\|\bm x\|^2\leq V_{\bm\theta_V}(\bm x)\leq p_2\|\bm x\|^2,
\end{equation}
with $p_1=\lambda_{\min}(\bm P)$ and $p_2=\lambda_{\max}(\bm P)+L_\varphi^2$, where $L_\varphi$ bounds the feature Lipschitz constant.

\begin{figure*}[!t]
\centering
\includegraphics[width=.91\textwidth]{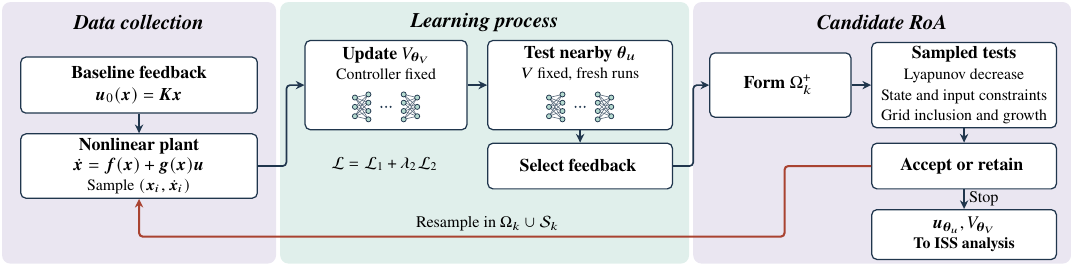}
\caption{{Learning framework and candidate RoA enlargement. Linear feedback is employed to generate the initial trajectories, which serve as the starting point for subsequent optimization. With the controller held fixed, $V$ is then updated by minimizing $\mathcal{L}$ over the current data. Then freeze $V$, run nearby controllers from common initial states, and accept the best admissible trial if its loss on fresh data is lower than the current controller's. The updated $V$ defines $\Omega_k^+$. On a common grid, require $\Omega_k^+$ to retain all grid points in $\Omega_k$ and add new ones. The retained sublevel and its shell supply admissible initial states for the next round. The cycle stops when the coverage target is met, no larger sublevel is accepted for a prescribed number of rounds, or the iteration limit is reached.}}
\label{fig:learning-workflow}
\end{figure*}

\section{{Controller Learning and RoA Estimation}}
\subsection{Loss Functions and Parameter Updates}
 For each candidate controller, define the following losses using its freshly collected dataset $\mathcal D$:
\begin{equation}\label{eq:losses}
\begin{aligned}
\mathcal L_1&=\frac1N\sum_{{i=1}}^{{N}}\operatorname{ReLU}\!\left(\frac{\partial V_{\bm\theta_V}(\bm x_i)}{\partial\bm x}\dot{\bm x}_i+aV_{\bm\theta_V}(\bm x_i)\right),\\
\mathcal L_2&=\frac1N\sum_{{i=1}}^{{N}}\left\|\frac{\partial V_{\bm\theta_V}(\bm x_i)}{\partial\bm x}\right\|^2,
\end{aligned}
\end{equation}
where $N$ is the total number of samples in $\mathcal D$ collected under the current candidate controller, $a>0$ is the prescribed decay rate, and $\operatorname{ReLU}(s)=\max\{s,0\}$. The first loss penalizes Lyapunov decrease violations, and the second penalizes large gradients of \(V_{\bm\theta_V}\), encouraging more gradual variation with respect to the state.   
The controller and Lyapunov parameters are updated alternately to reduce ${\mathcal L}=\mathcal L_1+\lambda_2\mathcal L_2$, where $\lambda_2\geq0$.


\subsection{Candidate Regions and Data Collection}
We seek an inner estimate of the RoA in the form of a sublevel set of the learned Lyapunov function. At the start of the $k$th region-enlargement iteration, let $\bm u_{\bm\theta_{u,k}}$ and $V_{\bm\theta_{V,k}}$ denote the retained controller and Lyapunov function, and let $c_k$ be the current sublevel threshold. The sublevel set and its adjacent outer shell are
\begin{equation}\label{eq:candidate-region-shell}
\begin{aligned}
\Omega_k&=\{\bm x:V_{\bm\theta_{V,k}}  \leq c_k\},\\
\mathcal S_k&=\{\bm x:c_k<V_{\bm\theta_{V,k}}  \leq c_k+\delta_k\},
\end{aligned}
\end{equation}
where $\delta_k>0$ specifies the shell width in Lyapunov value.

{Select admissible initial states from $\Omega_k\cup\mathcal S_k$. Let $V^+$ be the Lyapunov function obtained after the alternating updates. Evaluate $V^+$ on a uniform grid over $\mathcal X$ and choose a positive trial level $c^+$ from these values. This level defines the candidate sublevel set \mbox{$\Omega_k^+=\{\bm x\in\mathcal X:V^+(\bm x)\leq c^+\}$}. Apply the tests in Fig.~\ref{fig:learning-workflow} using the grid and fresh trajectories under the candidate controller. If all tests pass, accept the candidate feedback, Lyapunov function, and level together. Otherwise, retain the current ones.}  {Algorithm~\ref{alg:learning} summarizes the learning and region-enlargement procedure.} The algorithm accepts a candidate only if the state and input constraints are satisfied at all points checked by the grid and trajectory tests. Otherwise, it retains the previous controller and sublevel set.

\begin{algorithm}[H]
\caption{{Learning and candidate RoA enlargement}}
\label{alg:learning}
\small 
\begin{algorithmic}[1]
\STATE Initialize $\bm K,\bm P$, the networks, and an admissible level $c_0$. Set $\bm\pi\equiv\bm0$ and collect baseline data.
\FOR{each region-enlargement round $k$}
\STATE Copy the retained controller and $V$. Fix admissible starts in $\Omega_k\cup\mathcal S_k$, horizon, and sampling times.
\FOR{each prescribed alternating update}
\STATE Collect data under the current controller. With the controller fixed, update $\bm\theta_V$ by gradient descent on $\mathcal L$.
\STATE Fix $V$. Score the current and trial controllers on their own fresh runs.
\STATE Take the best admissible trial if it lowers $\mathcal L$. Otherwise keep the controller and reduce the search step.
\ENDFOR
\STATE Choose $c^+>0$ from the grid values of $V^+$ and form $\Omega_k^+$.
\STATE Check sampled decrease and admissibility on fresh candidate runs. On the grid, require $\Omega_k^+$ to keep all points in $\Omega_k$ and add new ones.
\STATE Accept the candidate feedback, $V^+$, and $c^+$ together if all tests pass. Otherwise keep the retained result.
\STATE Stop at the coverage target or the stagnation or iteration limit.
\ENDFOR
\STATE Return the retained feedback law $\bm u_{\bm\theta_u}$, $V_{\bm\theta_V}$.
\end{algorithmic}
\end{algorithm}

\begin{remark}
Algorithm 1 provides an iterative procedure for constructing and enlarging candidate operating regions by combining grid-based evaluation with trajectory-based assessment.  This procedure enables the progressive refinement and expansion of candidate operating regions using measured trajectory data, without requiring an explicit model of the nonlinear dynamics. From a theoretical perspective, the proposed analysis establishes sufficient conditions under which a candidate sublevel set serves as a forward-invariant inner estimate of the practical region of attraction, provided that a valid bound on the Lyapunov residual variation is available. {From a practical perspective, the candidate operating regions constructed by Algorithm 1 provide useful guidance for selecting initial states for the learned controller and progressively expanding its operating domain.} 
\end{remark}

\section{ISS-Based Stability Analysis}
 In this section, we analyze the learned Lyapunov function on \(\mathcal X\) using  ISS-based analysis framework driven by the decrease-residual discrepancy at unsampled states.

\subsection{From Sampled Decrease to a Residual Bound}\label{sec:VA}
For the final controller, write $V=V_{\bm\theta_V}$ and define the decrease residual along \eqref{system} as
\begin{equation}\label{eq:psi}
\Psi(\bm x)=\dot V(\bm x)+aV(\bm x),\qquad a>0.
\end{equation}
At sampled states, $\dot V(\bm x_i)$ is evaluated as $(\partial V(\bm x_i)/\partial\bm x)\dot{\bm x}_i$ using data collected under that controller.

 {Let $\mathcal P=\{\bm x_i\}_{i=1}^N\subset\mathcal X$ be a nonempty set of states sampled under the final controller.} Define
\begin{equation}\label{eq:coverage}
\begin{aligned}
\tau &=\sup_{\bm x\in\mathcal X}\min_{\bm x_i\in\mathcal P}\|\bm x-\bm x_i\|,~ \\
\varepsilon_{\rm tr} &=\max_{\bm x_i\in\mathcal P}\operatorname{ReLU}(\Psi(\bm x_i)),
\end{aligned}
\end{equation}
where $\tau$ quantifies state-space coverage, whereas $\varepsilon_{\rm tr}$ is the maximum sampled decrease violation.

Assumption~\ref{ass:plant} and the smooth network structure imply that $\Psi$ is continuously differentiable on a neighborhood of the compact set $\mathcal X$. Thus $\Psi$ is Lipschitz on $\mathcal X$ with some finite constant $L_\Psi$:
\begin{equation}\label{eq:residual-lipschitz}
|\Psi(\bm x)-\Psi(\bm y)|\leq L_\Psi\|\bm x-\bm y\|,
\quad \bm x,\bm y\in\mathcal X.
\end{equation}
When $\mathcal X$ is convex, the mean value theorem gives $L_\Psi=\max_{\bm z\in\mathcal X}\|\partial\Psi(\bm z)/\partial\bm z\|$. {Note that the  Lipschitz constant \(L_\Psi\) is introduced solely for stability analysis and is not used as a design parameter in the controller learning and optimization process.}

For each $\bm x\in\mathcal X$, let $\bm x_{i(\bm x)}$ be a nearest sample. Define the scalar sampling disturbance
\begin{equation}\label{eq:sampling-disturbance}
d(\bm x)=\Psi(\bm x)-\Psi(\bm x_{i(\bm x)}).
\end{equation}
It measures the change in the Lyapunov decrease residual between $\bm x$ and the nearest sample. By \eqref{eq:coverage} and \eqref{eq:residual-lipschitz},
\begin{equation}\label{eq:extension}
\begin{aligned}
|d(\bm x)|&\leq L_\Psi\|\bm x-\bm x_{i(\bm x)}\|\leq L_\Psi\tau,\\
\Upsilon&:=\varepsilon_{\rm tr}+L_\Psi\tau.
\end{aligned}
\end{equation}

\subsection{{ISS Estimate for the Sampling Disturbance}}\label{sec:iss-framework}
 
Along the plant~\eqref{system} under the learned feedback~\eqref{eq:policy}, the dissipation inequality is
\begin{equation}\label{eq:budget}
\begin{aligned}
\dot V&=-aV+\Psi(\bm x_{i(\bm x)})+d(\bm x)\\
&\leq-aV+\varepsilon_{\rm tr}+|d(\bm x)|.
\end{aligned}
\end{equation}
The scalar $d$ depends on the state and enters the ISS analysis through \eqref{eq:budget}.

\begin{proposition}\label{prop:iss-framework}
Let $d_t=\sup_{0\leq s\leq t}|d(\bm x(s))|$ along a closed-loop trajectory contained in $\mathcal X$. Under \eqref{eq:quadratic} and \eqref{eq:budget}, the state satisfies
\begin{equation}\label{eq:framework-estimate}
\|\bm x(t)\|\leq
\sqrt{\frac{p_2}{p_1}}e^{-at/2}\|\bm x(0)\|
+\sqrt{\frac{d_t+\varepsilon_{\rm tr}}{ap_1}} .
\end{equation}

{The estimate has the practical ISS form in Definition~\ref{def:practical-iss}.   When $\varepsilon_{\rm tr}=0$, the offset vanishes and the bound takes the ISS form in Definition~\ref{def:liss}.}
\end{proposition}

\emph{Proof:}   For  \eqref{eq:budget}, multiplying by the integrating factor $e^{as}$ yields
\[
\frac{\mathrm d}{\mathrm ds}\!\left(e^{as}V(\bm x(s))\right)
\leq e^{as}(\varepsilon_{\rm tr}+d_t).
\]
Integrating from $0$ to $t$ and dividing by $e^{at}$ gives
\begin{equation}\label{eq:comparison-convolution}
V(\bm x(t))\leq e^{-at}V(\bm x(0))
+\frac{\varepsilon_{\rm tr}+d_t}{a}(1-e^{-at}).
\end{equation}
Now use $p_1\|\bm x(t)\|^2\leq V(\bm x(t))$ and $V(\bm x(0))\leq p_2\|\bm x(0)\|^2$ in this bound  gives \eqref{eq:framework-estimate}. \hfill$\square$

 \begin{remark} \label{rem:iss-scope}
 The same learned function $V=V_{\bm\theta_V}$ is used at sampled and unsampled states. The samples determine $\varepsilon_{\rm tr}$, and the coverage bound \eqref{eq:extension} controls $d$ at every state in $\mathcal X$. Thus \eqref{eq:budget} and the ISS-based estimate \eqref{eq:framework-estimate} apply along trajectories in $\mathcal X$. Note that the sampling disturbance is state-dependent and is treated as a bounded input in the Lyapunov comparison analysis.
 \end{remark}

\subsection{Invariant Region and Practical Stabilization}
 
\begin{theorem} \label{thm:practical}
Suppose Assumption 1 holds and the learned Lyapunov function satisfies \eqref{eq:quadratic}. Let \(\Omega_\ell=\{x\in\mathcal X:V(x)\leq\ell\}\), where \(\ell>0\). Suppose that \(\Omega_\ell\) lies in the interior of \(\mathcal X\), \(u_{\theta_u}(\Omega_\ell)\subseteq\mathcal U\), and the residual bound \eqref{eq:budget} holds on \(\mathcal X\). If
\begin{equation}\label{eq:ultimate-1}
 a>\frac{\Upsilon}{\ell}=\frac{\varepsilon_{\rm tr}+L_\Psi\tau}{\ell},\end{equation}
then every trajectory starting in \(\Omega_\ell\) exists for all \(t\geq0\), remains in \(\Omega_\ell\), and satisfies \eqref{eq:framework-estimate}. In particular,
\begin{equation}\label{eq:ultimate}
\limsup_{t\to\infty}\|\bm x(t)\|
\leq\sqrt{\frac{\Upsilon}{ap_1}}.
\end{equation}
\end{theorem}

\emph{Proof:} On $V=\ell$, \eqref{eq:extension} and \eqref{eq:budget} imply $\dot V\leq-a\ell+\Upsilon<0$, giving forward invariance. The compact sublevel and local Lipschitz continuity of the closed-loop field ensure continuation for all time. Its defining inclusions ensure state and input admissibility. Taking $d_t\leq L_\Psi\tau$ in \eqref{eq:comparison-convolution} and using the lower bound in \eqref{eq:quadratic} yields \eqref{eq:ultimate}.\hfill$\square$

\begin{remark}
 {Under the  conditions of Theorem~\ref{thm:practical}, a valid upper bound $\bar\Upsilon\geq\Upsilon$ certifies forward invariance whenever $\bar\Upsilon<a\ell$. When such a bound is unavailable, grid and trajectory tests provide an empirical means of screening candidate sublevel sets. If training reduces the maximum sampled decrease violation to a level small relative to the coverage term, the term $L_\Psi\tau$ becomes the main contribution to the residual budget. For a fixed controller and Lyapunov function, relaxing the state or input constraints may permit a larger admissible sublevel threshold $\ell$. At a fixed $\ell$, increasing the prescribed decay rate $a$ makes the invariance condition easier to satisfy if the ratio $\bar\Upsilon/a$ decreases. For fixed $p_1$, a smaller ratio also tightens the ultimate state bound in \eqref{eq:ultimate-1}. These observations motivate treating $a$ as a design parameter and supplementing the average decrease loss with a penalty on the maximum sampled violation.}
\end{remark}

\begin{corollary}\label{cor:asymptotic}
Suppose that the domain and  conditions of Theorem 1 hold, the origin is an equilibrium, and \(\Psi(x)\leq0\) throughout \(\Omega_\ell\). Then, for every \(x(0)\in\Omega_\ell\),
\begin{equation}\label{eq:ideal-convergence}
|x(t)|\leq
\sqrt{\frac{p_2}{p_1}}e^{-at/2}|x(0)|,
\quad t\geq0.
\end{equation}
Then the origin is locally exponentially stable and \(\Omega_\ell\subseteq\mathcal R_A(0)\). 
\end{corollary}

\emph{Proof:} The ideal decrease condition gives $\dot V\leq-aV$ on $\Omega_\ell$, and hence $\Omega_\ell$ is forward invariant. Integrating the decrease inequality and applying \eqref{eq:quadratic} proves \eqref{eq:ideal-convergence}.\hfill$\square$

\section{Simulations}\label{sec:simulations}

\begin{figure}[!t]
\centering
\subfigure[{Trajectories of  $x_1(t)$}]{\includegraphics[width=.65\linewidth,trim=0 0 50 40,clip]{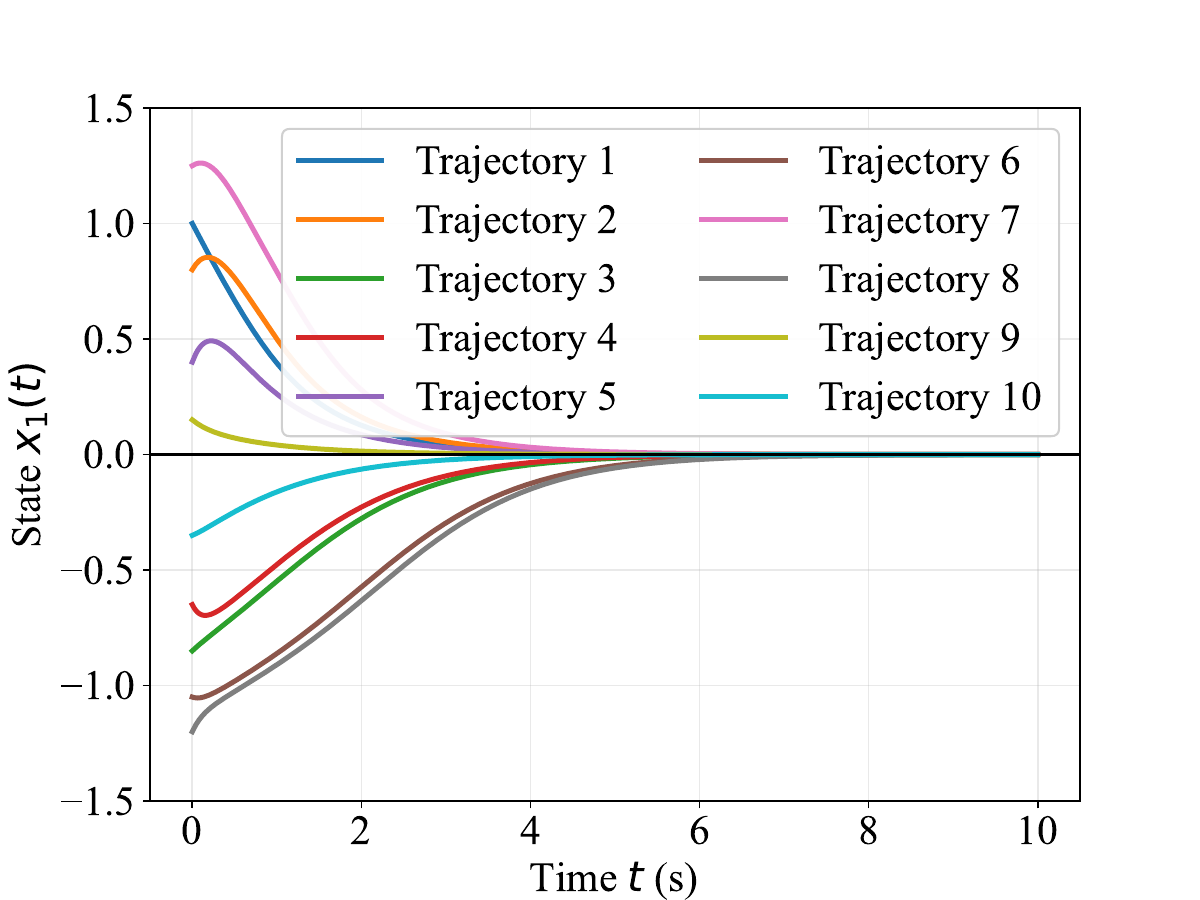}}\par
\subfigure[{Trajectories of $x_2(t)$}]{\includegraphics[width=.65\linewidth,trim=0 0 50 40,clip]{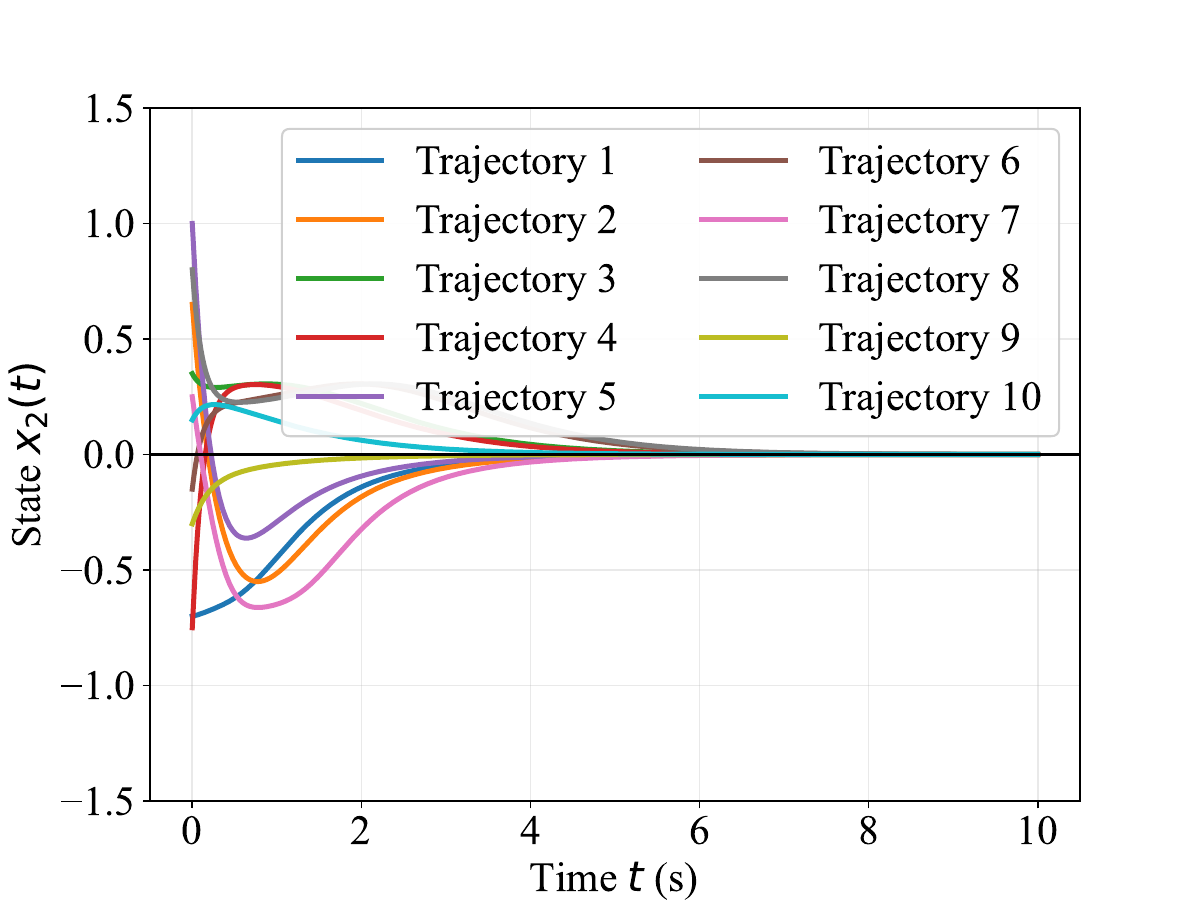}}\par
\subfigure[{Trajectories of the control input $u(t)$}]{\includegraphics[width=.65\linewidth,trim=0 0 50 40,clip]{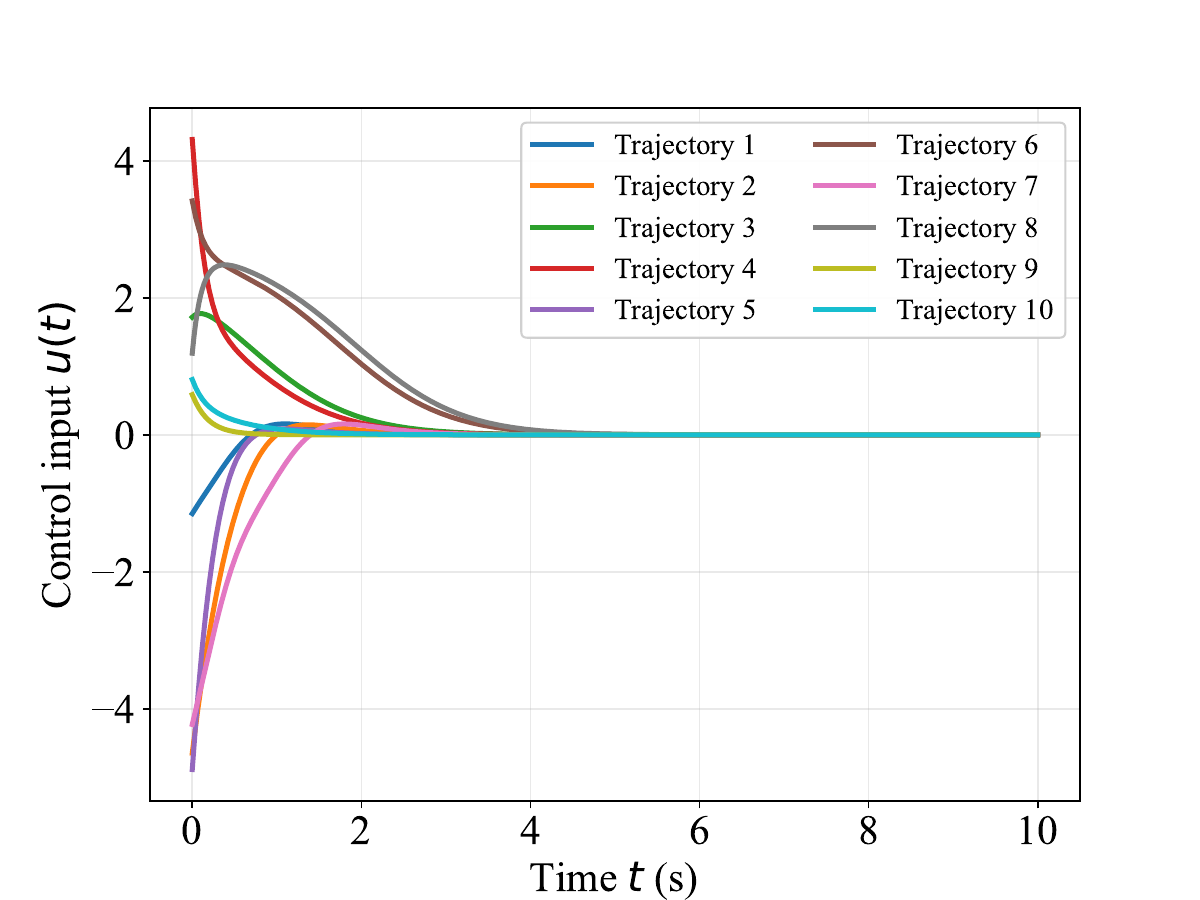}}
\caption{{Nominal responses from ten initial conditions.}}
\label{fig:sim-responses}
\end{figure}

Consider the following 2-nd order nonlinear system subject to matched uncertainties:
\begin{equation}\label{eq:sim-plant}
\begin{aligned}
\dot x_1&=x_2,\\
\dot x_2&=-2x_1-3x_2+4\tanh(x_1^3)+3\sin(x_1x_2)+u.
\end{aligned}
\end{equation}

For the feedback law and Lyapunov function in~\eqref{eq:policy}, we use $\bm K=[\,1;-1\,]$ and $\bm P=\left[\begin{smallmatrix}2.25 & 0.50 \\ 0.50 & 0.25\end{smallmatrix}\right]$. 
The compensation network and the bias-free Lyapunov feature network have layer widths $2$--$32$--$32$--$1$ and $2$--$24$--$24$--$8$, respectively.    We integrate the plant by fourth-order Runge--Kutta with a step of $0.02$ s. 
Each training collection uses $16$ equally spaced initial states on each of five circles with radii $0.2$, $0.5$, $0.8$, $1.1$, and $1.5$. The $80$ trajectories run for $4$ s each and yield $16{,}000$ state--derivative pairs. As in Algorithm~\ref{alg:learning}, we alternate the two parameter updates and collect new trajectories after each controller update. We use the loss terms in \eqref{eq:losses} with $a=0.1$ and $\lambda_2=10^{-3}$. After $80$ initial Lyapunov updates, we perform $60$ cycles of $16$ Lyapunov updates and one controller update.  {We train both networks with Adam, as in a controller-synthesis experiment reported in \cite{ZhongPolarNet2026}.   The learning rates are $2\times10^{-3}$ for the Lyapunov features and $4\times10^{-3}$ for the controller. }

\begin{figure}[!t]
	\centering
	\subfigure[]{\includegraphics[width=.48\linewidth,trim=8 0 46 38,clip]{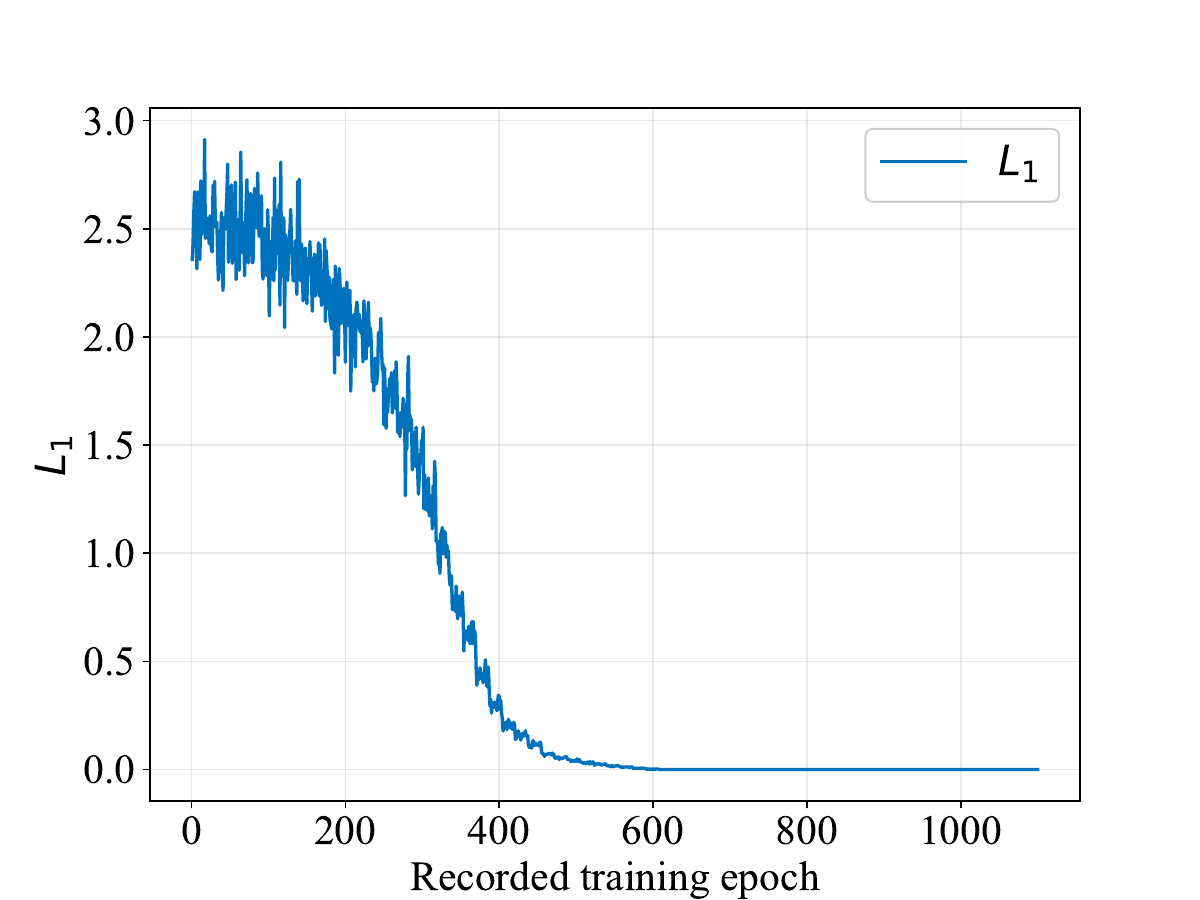}}\hfill%
	\subfigure[]{\includegraphics[width=.48\linewidth,trim=8 0 46 38,clip]{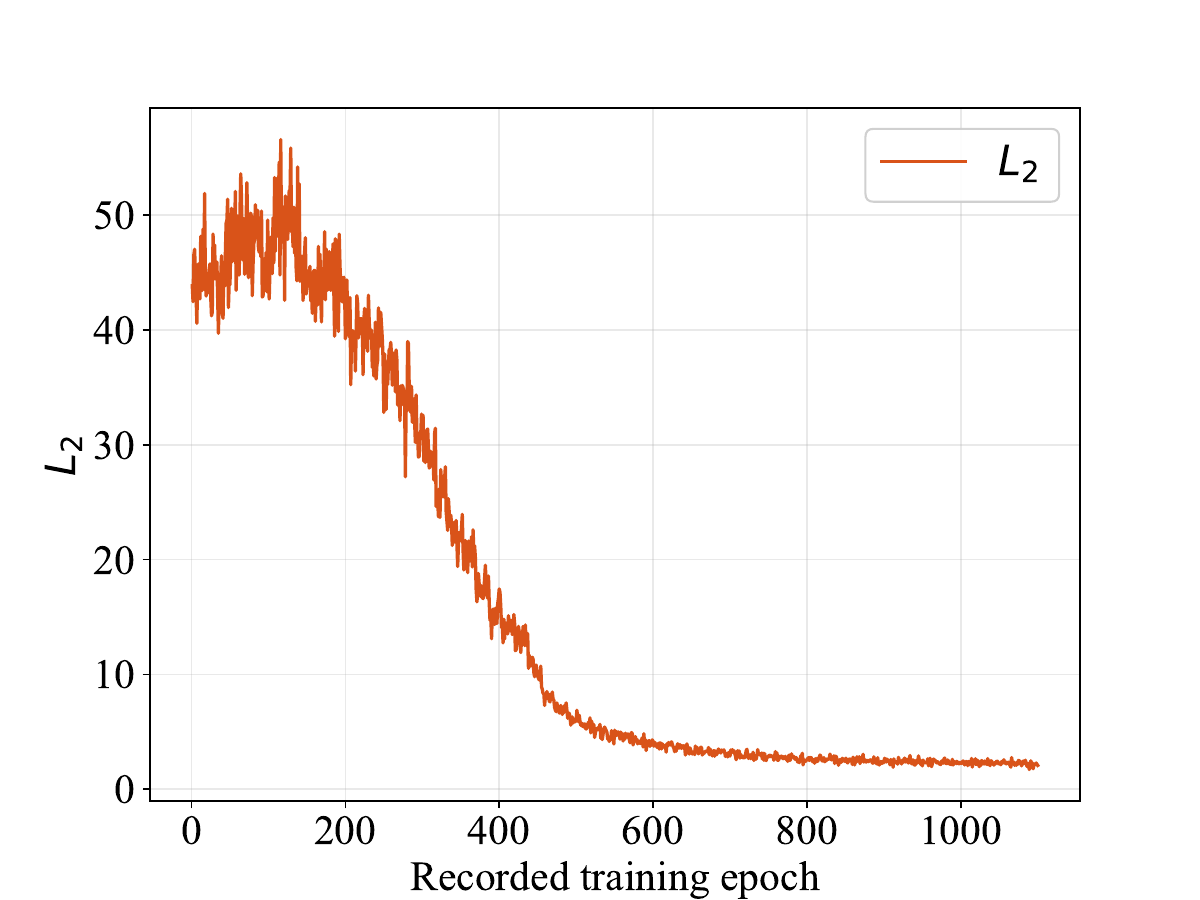}}
	\caption{{Training losses. (a) Decrease loss $\mathcal L_1$. (b) Gradient regularizer $\mathcal L_2$.}}
	\label{fig:sim-losses}
\end{figure}

\begin{figure}[!t]
	\centering
	\subfigure[]{\makebox[.48\linewidth]{\includegraphics[height=.36\linewidth,trim=132 32 58 70,clip]{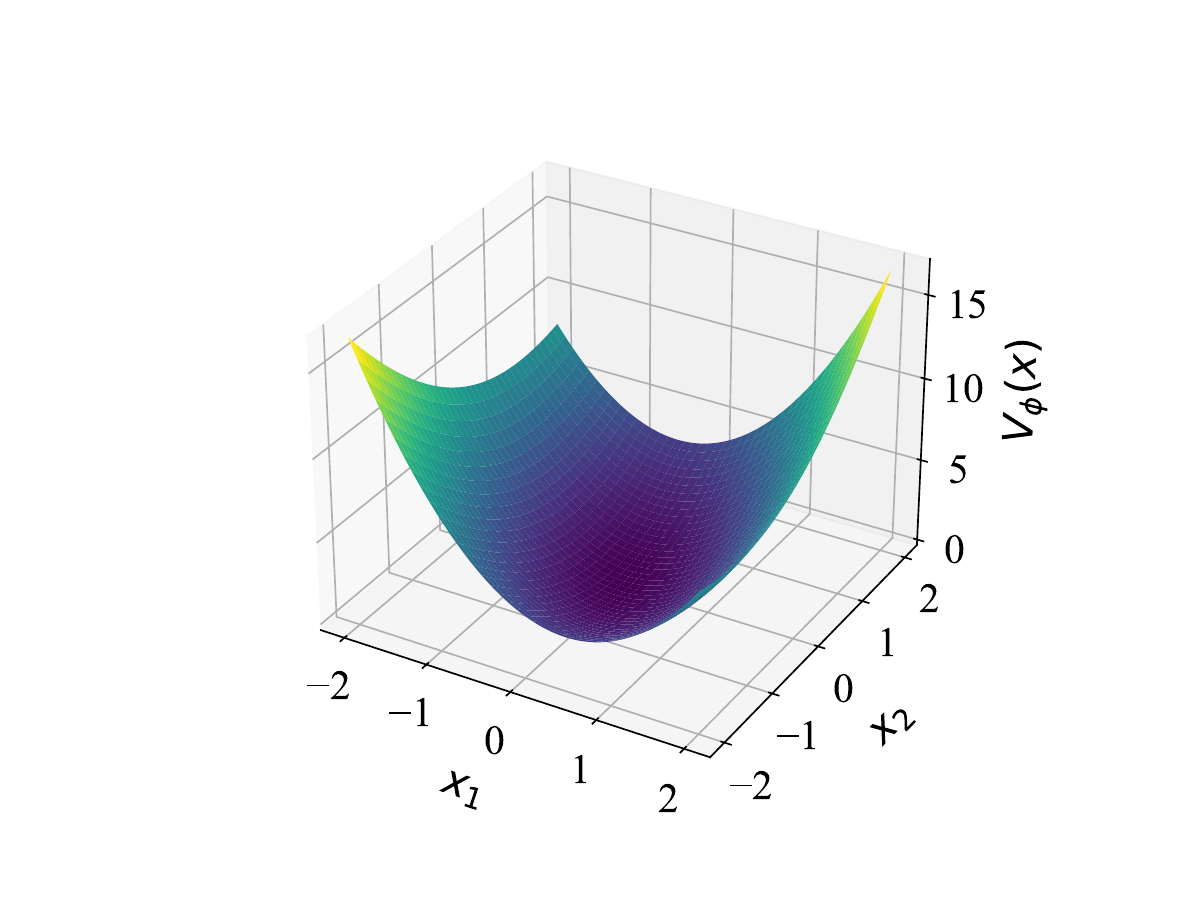}}}\hfill%
	\subfigure[]{\includegraphics[width=.48\linewidth,trim=8 0 46 38,clip]{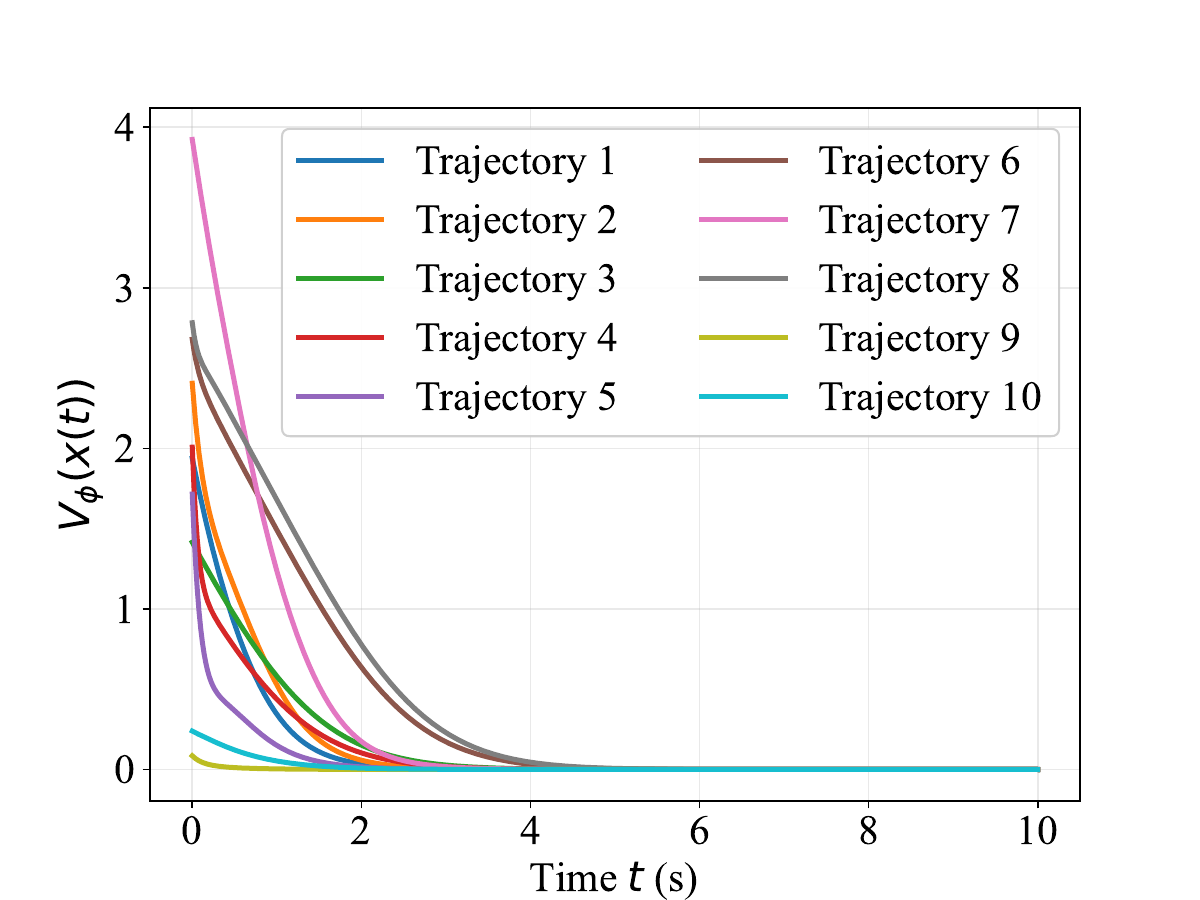}}
	\caption{{Learned Lyapunov function. (a) Surface. (b) Values along different initial conditions.}}
	\label{fig:sim-lyapunov}
\end{figure}

\begin{figure}[!t]
	\centering
	\subfigure[]{\includegraphics[width=.475\linewidth,trim=66 0 97 38,clip]{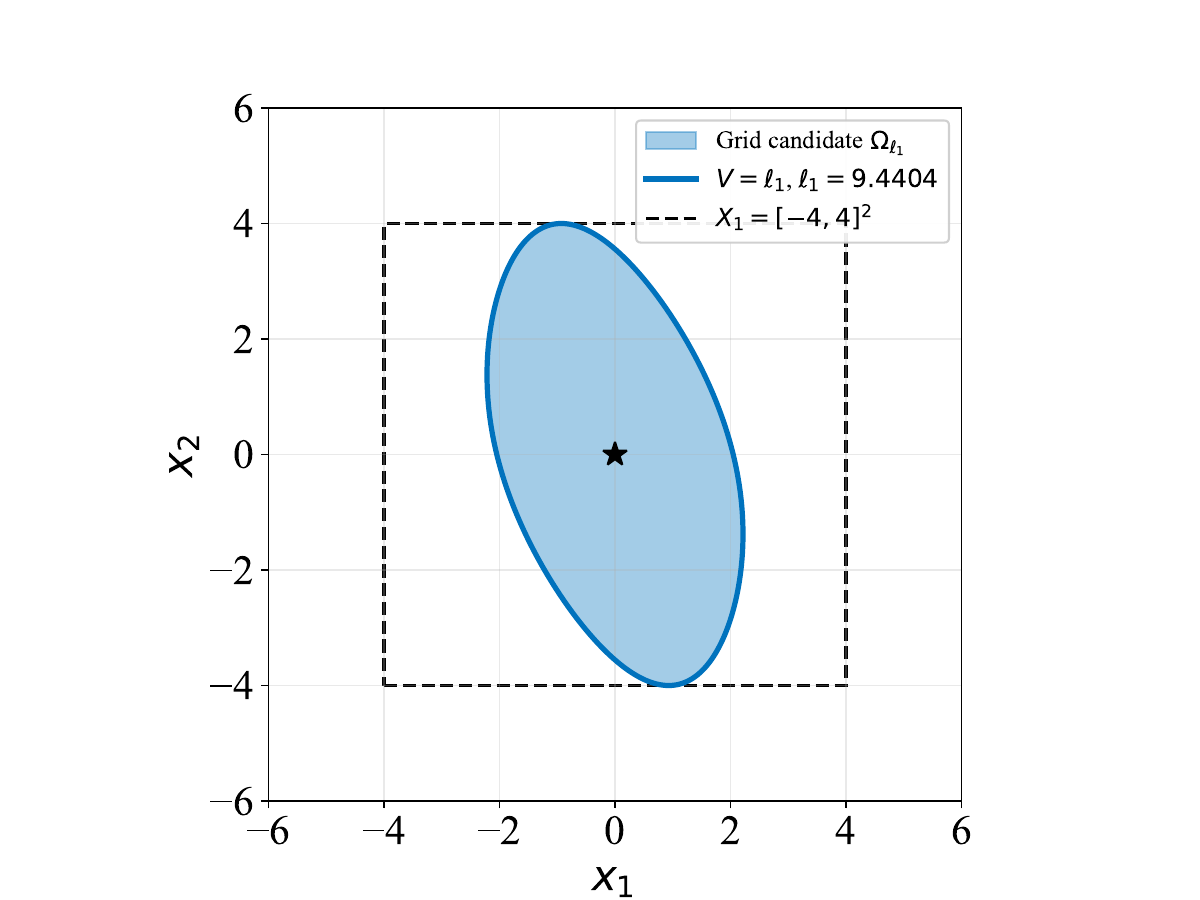}}\hspace{.035\linewidth}%
	\subfigure[]{\includegraphics[width=.475\linewidth,trim=66 0 97 38,clip]{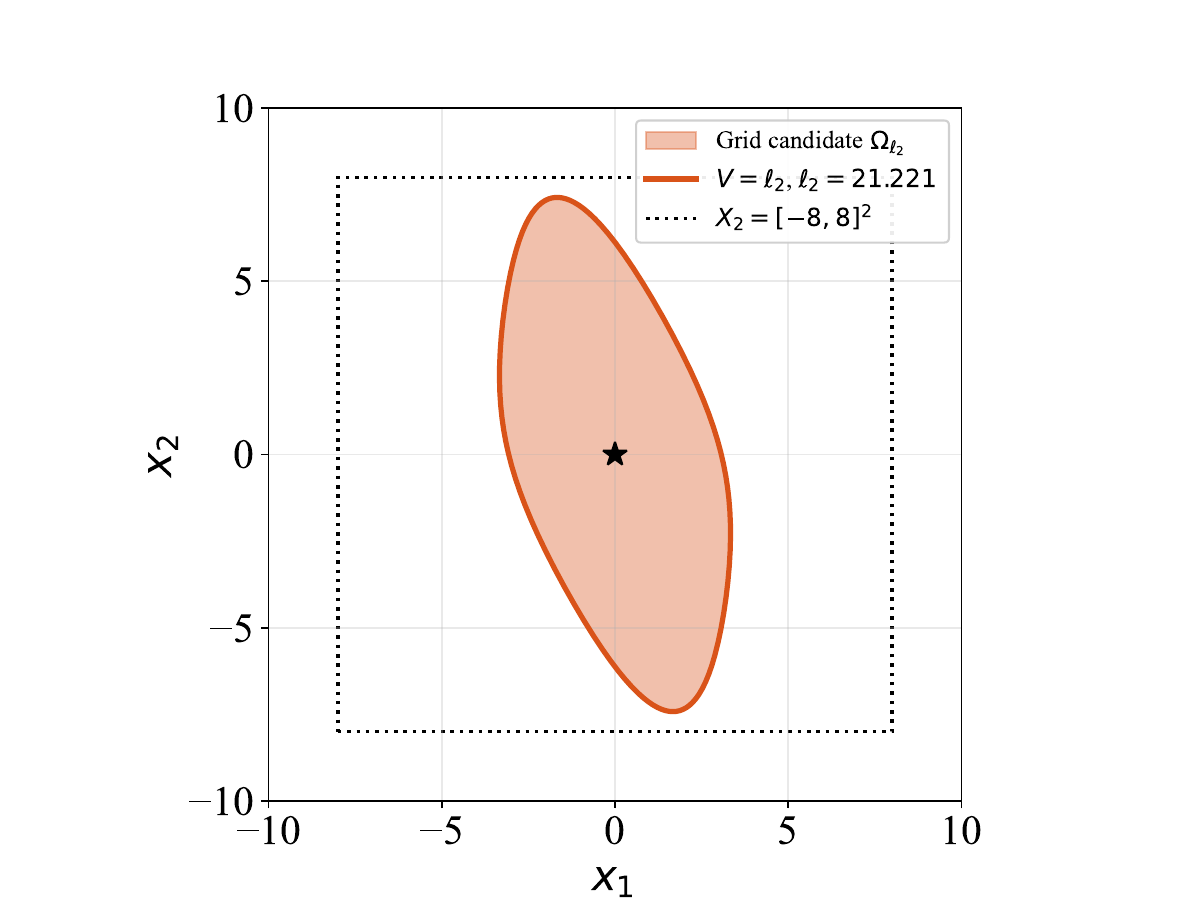}}
	\caption{{Numerical estimates of the practical RoA. (a) Case 1. (b) Case 2.}}
	\label{fig:sim-roa}
\end{figure}
Fig.~\ref{fig:sim-responses}  shows the closed-loop states and applied input from ten test initial states. 
 {For each of the ten initial conditions, both states $x_1(t)$ and $x_2(t)$ and the applied input $u(t)$ converge toward zero over the $10$-s simulation horizon.} 
Fig. \ref{fig:sim-losses} shows the loss histories over $1100$ updates, ending at $\mathcal L_1=0$ and $\mathcal L_2=2.0809$. Fig. \ref{fig:sim-lyapunov} shows the learned $V$ and its evolution along the same test trajectories.  

With the learned controller and Lyapunov function fixed,
we numerically estimate the  practical RoA
under two state constraints, $\mathcal X_1=[-4,4]^2$
(Case 1) and $\mathcal X_2=[-8,8]^2$ (Case 2),   respectively.
Both grids have a spacing of $0.02$, and the input
constraint is $\mathcal U=[-15,15]$. For each case,
we search for the largest sublevel set
$
\Omega_\ell  
$.
In Fig. 5, the respective levels are 9.44038
and 21.2206,   based on 61,841 and 163,561 grid
points, respectively. At the same input limit,
enlarging the state set from $\mathcal X_1$ to
$\mathcal X_2$ yields a larger estimated practical
RoA. Enlarging $\mathcal U$ can also increase the
estimated region, although further details are
omitted due to page limits. The resulting sublevel sets provide numerical
estimates of candidate practical regions of
attraction. {In practice, these regions serve as
estimated operating regions from which initial
states can be selected for the learned controller.}

\section{Conclusion}
 This paper developed an ISS framework to extend Lyapunov analysis to unsampled states. We treated the difference between the Lyapunov decrease residual at a state and that at its nearest sample as a scalar disturbance. By combining a bound on this disturbance with the largest sampled decrease violation, we derived a scalar test for forward invariance and an explicit ultimate state bound. The test dispenses with repeated formal counterexample searches. An admissible invariant sublevel set provides an inner estimate of the practical RoA for any positive tolerance at least as large as the ultimate bound. When the origin is an equilibrium and the prescribed decrease holds throughout the sublevel set, trajectories starting there converge exponentially to the origin. The simulations illustrated nominal stabilization and the screening of candidate sublevel sets. Future work will focus on establishing probabilistic stability guarantees for candidate RoA and validating the proposed algorithm on   physical platforms.

\normalcolor
\begingroup
\renewcommand{\refname}{\textcolor{black}{References}} 

\endgroup


\begin{thebibliography}{99}
	\bibitem{Boffi2020}
	N. M. Boffi, S. Tu, N. Matni, J.-J. E. Slotine, and V. Sindhwani,
	``Learning stability certificates from data,'' in \emph{Proceedings of the Conference on Robot Learning}, 2021.

	\bibitem{khalil2002nonlinear}
	{H.~K. Khalil, \emph{Nonlinear Systems}, 3rd~ed. Upper Saddle River, NJ, USA: Prentice Hall, 2002.}

	\bibitem{Chang2019}
	Y.-C. Chang, N. Roohi, and S. Gao, ``Neural Lyapunov control,'' in
	\emph{Advances in Neural Information Processing Systems}, vol. 32, 2019.

	\bibitem{Zhou2022}
	R. Zhou, T. Quartz, H. De Sterck, and J. Liu, ``Neural Lyapunov control of unknown nonlinear systems with stability guarantees,''
	in \emph{Advances in Neural Information Processing Systems}, vol. 35, pp. 29113--29125, 2022.

	\bibitem{Wei2024}
	S. Wei, P. Krishnamurthy, and F. Khorrami, ``Neural Lyapunov control for nonlinear systems with unstructured uncertainties,''
	in \emph{Proceedings of the American Control Conference}, 2023, pp. 1901--1906.

	\bibitem{YangOutputFeedback2024}
	L. Yang, H. Dai, Z. Shi, C.-J. Hsieh, R. Tedrake, and H. Zhang, ``Lyapunov-stable neural control for state and output feedback: A novel formulation,''
	in \emph{Proceedings of the 41st International Conference on Machine Learning}, vol. 235, 2024.

	\bibitem{LiuPINN2025}
	J. Liu, Y. Meng, M. Fitzsimmons, and R. Zhou, ``Physics-informed neural network Lyapunov functions: PDE characterization, learning, and verification,''
	\emph{Automatica}, vol. 175, Art. no. 112193, 2025.

	\bibitem{ZhouString2025}
	{
		J. Zhou, H. Wu, L. Yan, and K. Yang,
		``Synthesis and verification of string stable control for interconnected systems via neural sISS certificate,''
		in \emph{Proceedings of the International Conference on Learning Representations}, 2025.
	}

\bibitem{Strasser2025Koopman}
R. Str\"asser, M. Schaller, K. Worthmann, J. Berberich, and F. Allg\"ower,  {Koopman-Based Feedback Design With Stability Guarantees}, {\it IEEE Trans. Autom. Control}, vol. 70, no. 1, pp. 355--370, 2025.

	\bibitem{WangDissipativity2026}
	H. Wang, K. Miao, D. de S. Madeira, and A. Papachristodoulou, ``Designing neural controllers with optimality and stability guarantees by learning input--output dissipativity,''
	\emph{Automatica}, vol. 191, Art. no. 113120, 2026.

\bibitem{ZhongPolarNet2026}
 {Y. Zhong, J. Cheng, H. Ye, and Y. Zhou, ``PolarNet: Single-minima neural network for modeling Lyapunov functions,'' arXiv:2605.09546, 2026.}

	\bibitem{YeSongHuangOutputRegulation}
 {H. Ye, Y. Song, and J. Huang, ``Stability guaranteed learning of robust output regulators for uncertain nonlinear systems,'' submitted to  {\it IEEE Trans. Autom. Control}.}

	\bibitem{SlotineJ1991}
	J.-J. E. Slotine and W. Li, \emph{Applied Nonlinear Control}.
	Englewood Cliffs, NJ, USA: Prentice-Hall, 1991.

	\bibitem{RL-control}
	G. Jing, H. Bai, J. George, A. Chakrabortty, and P.  Sharma, ``Distributed multiagent reinforcement learning based on graph-induced local value functions,'' {\it IEEE Trans. Autom. Control}, vol. 69, no. 10, pp. 6636--6651, 2024.

	\bibitem{lyapunov1992}
	A.  Lyapunov, ``The general problem of the stability of motion,'' \emph{International Journal of Control}, vol.~55, no.~3, pp.~531--534, 1992.

	\bibitem{serpen2005empirical}
	G.~Serpen, ``Empirical approximation for Lyapunov functions with artificial neural nets,'' in \emph{Proceedings of the International Joint Conference on Neural Networks}, 2005.

	\bibitem{WeiS2026}
	S. Wei, P. Krishnamurthy, and F. Khorrami, ``Robust neural Lyapunov control for nonlinear systems with quadratically bounded disturbances,''
	\emph{International Journal of Robust and Nonlinear Control}, vol. 36, no. 4, pp. 2299--2311, 2026.

	\bibitem{WeiLipschitz2026}
	S. Wei, P. Krishnamurthy, and F. Khorrami, ``Learning robust control Lyapunov functions through Lipschitz neural networks,'' arXiv:2607.03713, 2026.

	\bibitem{SamanipourPoonawala2024}
	P. Samanipour and H. A. Poonawala, ``Stability analysis and controller synthesis using single-hidden-layer ReLU neural networks,'' {\it IEEE Trans. Autom. Control}, vol. 69, no. 1, pp. 202--219, January 2024.

	\bibitem{ZhouVector2026}
	J. Zhou, Y. Wang, and K. Yang, ``Neural vector Lyapunov--Razumikhin certificates for delayed interconnected systems,'' in \emph{Proceedings of the 43rd International Conference on Machine Learning}, vol. 306, 2026.

	\bibitem{Hornik1989}
	K.~Hornik, M.~Stinchcombe, and H.~White, ``Multilayer feedforward networks are universal approximators,'' \emph{Neural Networks}, vol.~2, no.~5, pp.~359--366, 1989.
\end{thebibliography}
\end{document}